\documentclass[pdflatex,sn-nature]{sn-jnl}

\usepackage{graphicx}
\usepackage{multirow}
\usepackage{amsmath,amssymb,amsfonts}
\usepackage{booktabs}
\usepackage{xcolor}
\usepackage{textcomp} 
\usepackage{placeins} 

\begin{document}

\title[\textit{CellDev-LLM} for Cellular Dynamics]{\textit{CellDev-LLM\nocorr}: A Multimodal Large Language Model Framework for Predicting Cellular Dynamics during \textit{Caenorhabditis elegans} Embryogenesis}

\author[1,2]{\fnm{Jingfeng} \sur{Pan}}\email{jfpan01@uchicago.edu}

\author*[2,3,4]{\fnm{Manuel} \sur{Sch\"urch}}\email{manuel@ds.dfci.harvard.edu}

\author*[2,5]{\fnm{Guoye} \sur{Guan}}\email{guoye\_guan@dfci.harvard.edu}

\affil[1]{\orgdiv{Department of Computer Science}, \orgname{University of Chicago}, \orgaddress{\city{Chicago}, \state{IL}, \country{USA}}}

\affil[2]{\orgdiv{Department of Data Science}, \orgname{Dana-Farber Cancer Institute}, \orgaddress{\city{Boston}, \state{MA}, \country{USA}}}

\affil[3]{\orgdiv{Department of Biostatistics}, \orgname{Harvard T.H. Chan School of Public Health}, \orgaddress{\city{Boston}, \state{MA}, \country{USA}}}

\affil[4]{\orgdiv{Department of Stem Cell and Regenerative Biology}, \orgname{Harvard University}, \orgaddress{\city{Cambridge}, \state{MA}, \country{USA}}}

\affil[5]{\orgdiv{Department of Systems Biology}, \orgname{Harvard Medical School}, \orgaddress{\city{Boston}, \state{MA}, \country{USA}}}

\abstract{%
Here we ask whether representations from a pretrained multimodal large language model can predict the behavior of individual cells during \emph{Caenorhabditis elegans} embryogenesis. Our framework, \textit{CellDev-LLM}, serializes a short window of a cell's history (cell size, age and reporter-based gene expression assigned by cell identity) as text, optionally adds an image of the cell, extracts frozen embeddings from Gemma~3~4B and trains lightweight predictors on them. Using cell-resolved time-lapse data from one wild-type embryo and five cell-level train--test splits, we evaluated prediction of terminal fate, time to division and future measurements. Given the same measurements, \textit{CellDev-LLM} performed comparably to the best conventional baselines: averaged over the five splits, its seven-class fate accuracy was 73.9\% (baseline, 73.0\%) and its mean absolute error for time to division was 5.50 time points (baseline, 5.55). Adding a segmented image raised fate accuracy to 79.3\%. For both tasks, adding cell size and age to gene expression and lengthening the input window improved performance. Together, these tasks and matched baselines provide a benchmark for cell-level developmental prediction with multimodal large language models, in which text and images enter through a single input interface.
}

\maketitle

\section*{Introduction}

During embryogenesis, cells grow, divide, differentiate and adopt their fates in a tightly coordinated sequence. How much can a short history of a cell's size, shape and gene expression tell us about its future, such as its terminal fate or the timing of its next division? This is a basic question for developmental biology, and modeling how cellular states change over time is equally important in systems biology and disease research. Traditional approaches have often relied on handcrafted features and task-specific models, which must be designed separately for each data type and prediction target.

In single-cell biology, pretrained transformer models such as \textit{Geneformer}, \textit{scGPT} and \textit{scFoundation} support diverse downstream tasks \cite{Theodoris2023,Cui2024,Hao2024}. General-purpose large language models (LLMs) have also been applied to cellular data directly, by rewriting expression profiles as ranked gene names \cite{Levine2024,Rizvi2025}, by aligning expression profiles with natural-language descriptions \cite{Schaefer2025CellWhisperer} or by using LLM-derived embeddings as input features for simple predictors \cite{ChenZou2025GenePT}. Building on such rank-ordered representations, \textit{CellGemma} extends a Gemma~4 backbone with 19,881 dedicated human gene tokens and predicts transcriptional responses to small-molecule, genetic, cytokine and clinical perturbations \cite{CellGemma2026}. In parallel, pretrained LLMs have been repurposed for numerical time-series forecasting \cite{Gruver2023,Zhou2023OFA,Jin2024TimeLLM}, although careful ablations indicate that their benefit over simpler forecasting models is often limited \cite{Tan2024}. These developments motivate models of cells that simulate how cellular states change over time \cite{Bunne2024}. Our long-term goal is such a model: one that forecasts a cell's future developmental properties from a sliding window of observations.

As a first step toward this goal, we investigate whether representations from a pretrained multimodal large language model, which accepts both text and images, capture predictive information about cellular development. We use the Gemma~3~4B model \cite{GemmaTeam2025} and apply it to data derived from \emph{Caenorhabditis elegans} embryogenesis. \emph{C.~elegans} is well suited to this question. Its embryonic cell lineage is essentially invariant and has been fully described \cite{Sulston1983}, and it can be traced automatically from 4D microscopy \cite{Bao2006}. Along this lineage, gene expression has been measured at cellular resolution with promoter reporters, protein reporters and single-cell RNA sequencing \cite{Murray2008,Murray2012,Ma2021,Packer2019}, and whole-embryo, time-lapse atlases now provide cell-resolved three-dimensional morphology for most cells generated during embryogenesis \cite{Cao2020CShaper,Guan2025CMap}. Moreover, embryonic cell-cycle timing in \emph{C.~elegans} is highly reproducible and closely tied to lineage and fate \cite{Bao2008,Ho2015}. The embryo therefore offers well-defined ground truth for both terminal fate and division timing.

Predicting cell fate from early observations is a long-standing problem. Live-cell imaging has shown that cellular appearance and behavior carry information about future fate: image patches and cell movement predicted hematopoietic lineage choice up to three generations before molecular markers became detectable \cite{Buggenthin2017}, time-resolved morphodynamic features predicted final fate in the differentiating \emph{Xenopus} mucociliary epithelium \cite{tolonen2025morphodynamics}, and generative, contrastive and temporal-attention models have predicted fate or outcome from time-lapse microscopy of individual cells \cite{cunha2025ai4cellfate,Burger2026}. In \emph{C.~elegans}, three-dimensional shape descriptors computed for about 400,000 segmented cell regions from 17 embryos characterized cytokinesis and cell migration, as well as lineage- and fate-associated differences in cell shape \cite{Guan2024Membranes}.

Single-cell omics provides a complementary view. Clonal lineage tracing combined with single-cell transcriptomics revealed primed fate potential in progenitors, but also fate biases not detectable in their transcriptomes \cite{Weinreb2020}; multimodal lineage tracing links clonal history to transcriptomic and chromatin-accessibility states \cite{jindal2024celltagmulti}; and \textit{Deep Lineage} predicts early fate biases from time-series single-cell RNA sequencing with matched lineage tracing \cite{sadria2024deeplineage}. Even low-degree polynomial models on selected genes can predict fate with reasonable accuracy \cite{ma2017polynomial}. Trajectory-inference methods such as RNA velocity, optimal transport and \textit{CellRank}, together with their extensions to time-course, multiview and spatial data, infer future states or fate probabilities \cite{LaManno2018,Schiebinger2019,Lange2022,Weiler2024CellRank2,Klein2025moscot}, and \textit{LineageOT} adds lineage information, including for \emph{C.~elegans} embryogenesis \cite{Forrow2021}. Most of these studies, however, focus on selected lineages or stages and a few fate classes rather than following every cell of an embryo continuously.

Development also involves continuous changes in cellular state and discrete events such as division. In single-cell omics, \textit{scNODE}, \textit{PRESCIENT} and \textit{Dynamo} model continuous expression dynamics and predict future or unobserved states \cite{zhang2024scnode,yeo2021prescient,Qiu2022Dynamo}. In imaging, deep learning has timed cleavage stages and predicted future morphology in videos of human embryos \cite{sharma2023cleavage,sharma2025forecasting}, whereas \textit{DetecDiv} and a cell-cycle variational autoencoder detect divisions or classify the current cell-cycle phase rather than predicting when a cell will next divide \cite{aspert2022detecdiv,bonte2025ccvae}. Cell-resolved morphological data from \emph{C.~elegans} embryos have so far been used mainly to characterize division, migration and fate-associated states from cell shape \cite{Guan2024Membranes}; here, we ask whether a short history of such measurements can classify a cell's annotated fate and estimate the time remaining until its next division.

Our setting combines cell-resolved, time-lapse morphology for cells sampled across a living embryo with expression profiles assigned to each cell, and uses these data for three supervised targets: terminal fate, time to division and future cellular state. Cells are drawn from the whole embryo from the 2-cell stage onwards, and fate labels span seven terminal categories. These targets are shaped by lineage, because cells with a shared history often have related fates and division schedules \cite{Sulston1983,Bao2008,Ho2015}; as a first step, however, we predict each cell's outcomes from its measurement history, optionally paired with an image of the cell and its surroundings. Single-cell LLM studies use static expression profiles or gene descriptions \cite{Levine2024,Rizvi2025,Schaefer2025CellWhisperer,ChenZou2025GenePT,CellGemma2026}, LLM-based forecasters target generic numerical time series \cite{Gruver2023,Zhou2023OFA,Jin2024TimeLLM}, and a vision--language model has been used to describe whole-embryo images in natural language \cite{Neu2026InVitroVision}. By contrast, we use a multimodal large language model to represent the measurement histories of individual cells and train predictors of developmental outcomes on these representations.

In this study, we define three tasks that capture complementary aspects of development:
\begin{enumerate}
    \item \emph{Cell fate prediction}: given \(L_{\text{in}}\) consecutive observations of a cell, predict its terminal fate.
    \item \emph{Cell division prediction}: given \(L_{\text{in}}\) consecutive observations of a cell that will later divide, predict the number of time points remaining until its division.
    \item \emph{Time-series prediction}: given \(L_{\text{in}}\) consecutive observations of a cell, predict its measurements at the next \(L_{\text{out}}\) time points.
\end{enumerate}
Unless otherwise stated, we used \(L_{\text{in}} = L_{\text{out}} = 5\).

We compared frozen Gemma~3 embeddings with conventional predictors given the same input windows and train--test splits, and tested how image input, gene-panel size and temporal context affected performance. The three tasks and matched baselines thus form a benchmark for evaluating multimodal large language model representations of developing cells.

\section*{Results}

\subsection*{Overview of the \textit{CellDev-LLM} framework and benchmark tasks}

\begin{figure*}[!tbp]
\centering
\includegraphics[width=1.0\textwidth]{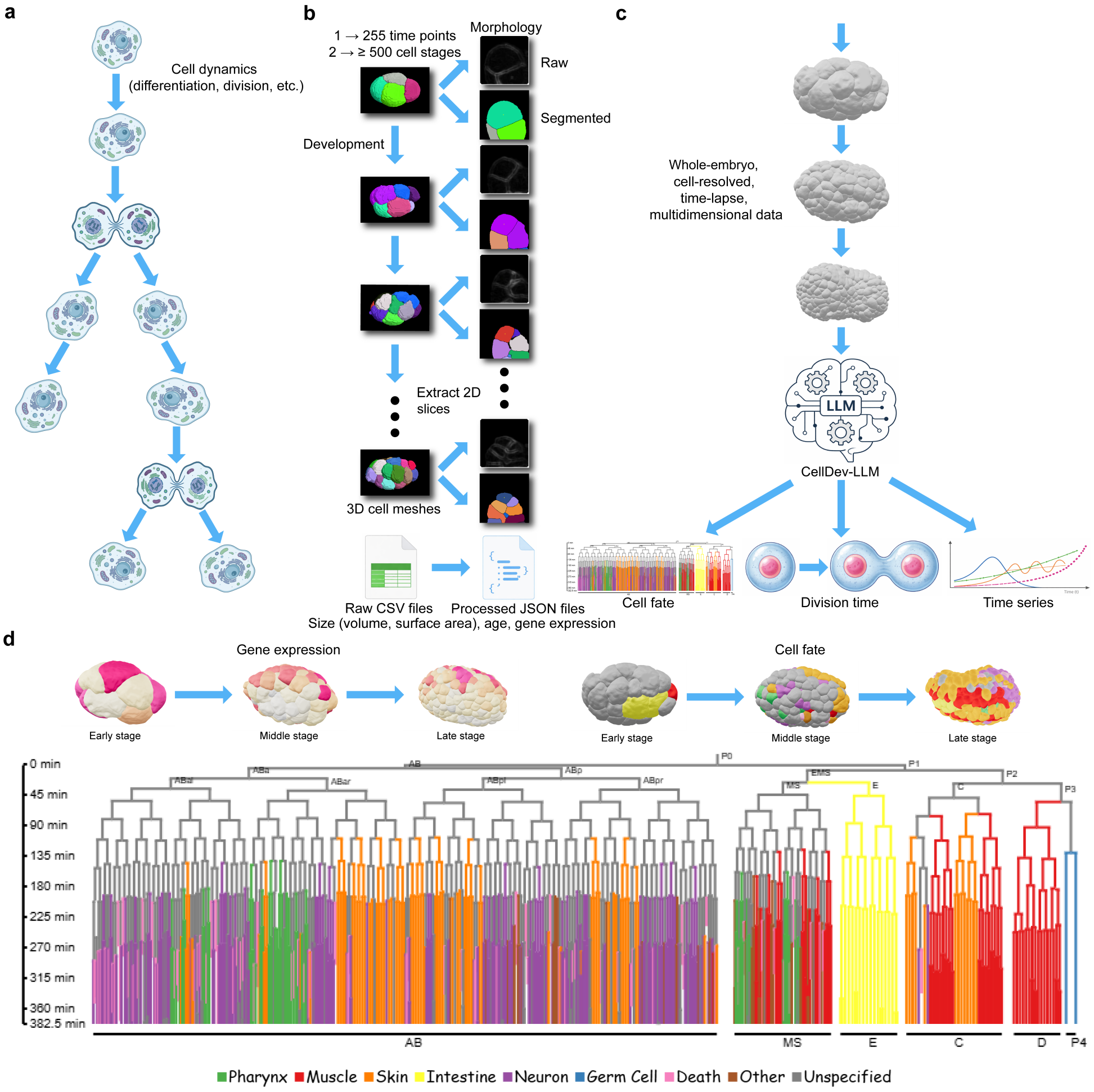}
\caption{\textbf{\textit{CellDev-LLM} framework and the \emph{C.~elegans} embryogenesis benchmark.}
\textbf{a,} Schematic of cellular dynamics during development, in which cells grow, divide and differentiate.
\textbf{b,} Data processing. Whole-embryo 3D cell segmentations (shown as cell meshes) over 255 time points (approximately 1.5-min intervals), from the 2-cell stage to embryos containing at least 500 cells; 2D slices through each cell were extracted from the raw-membrane and segmentation volumes, yielding raw-membrane and segmented images. In parallel, raw CSV tables were converted into processed JSON files containing cell size (volume and surface area), cell age and gene expression.
\textbf{c,} Whole-embryo, cell-resolved time-lapse data are provided to \textit{CellDev-LLM}, which is evaluated on three tasks: cell fate prediction, cell division prediction and time-series prediction.
\textbf{d,} Gene expression (left) and cell fate (right) mapped onto the embryo at early, middle and late stages, together with the lineage tree from the CMOS database \cite{CMOS_CityU} showing annotated terminal fates (pharynx, muscle, skin, intestine, neuron, germ cell, death, other and unspecified) across the AB, MS, E, C, D and P4 lineages. The germ-cell annotation corresponds to the germline class in Fig.~\ref{fig:cellfate}. The vertical axis indicates developmental time.}
\label{fig:framework}
\end{figure*}

Figure~\ref{fig:framework} summarizes the study design. All experiments used one wild-type embryo from the CMOS database (sample WT\_Sample1) \cite{CMOS_CityU,Cao2020CShaper,Guan2025CMap}, imaged at 255 time points at approximately 1.5-min intervals from the 2-cell stage to more than 500 cells, together with gene-expression profiles measured in separate reporter embryos and assigned to each cell by its lineage identity (Methods). For each cell and time point, we serialized volume, surface area, age and gene expression as text and extracted a 2D slice through the cell from the raw-membrane and segmentation volumes (Fig.~\ref{fig:framework}b). In image-based experiments, the model received the serialized text of the whole input window together with the slice from the last input time point. These inputs were used for the three tasks (Fig.~\ref{fig:framework}c). The lineage tree (Fig.~\ref{fig:framework}d) shows that some lineages are dominated by a single fate (intestine in E and muscle in D), whereas AB gives rise to neurons, skin, pharynx and other fates \cite{Sulston1983}. Lineage therefore narrows the possible fates of many cells, although cells in the AB lineage can still give rise to several tissues.

\subsection*{Model comparison and selection}

\begin{figure*}[!tbp]
\centering
\includegraphics[width=1.0\textwidth]{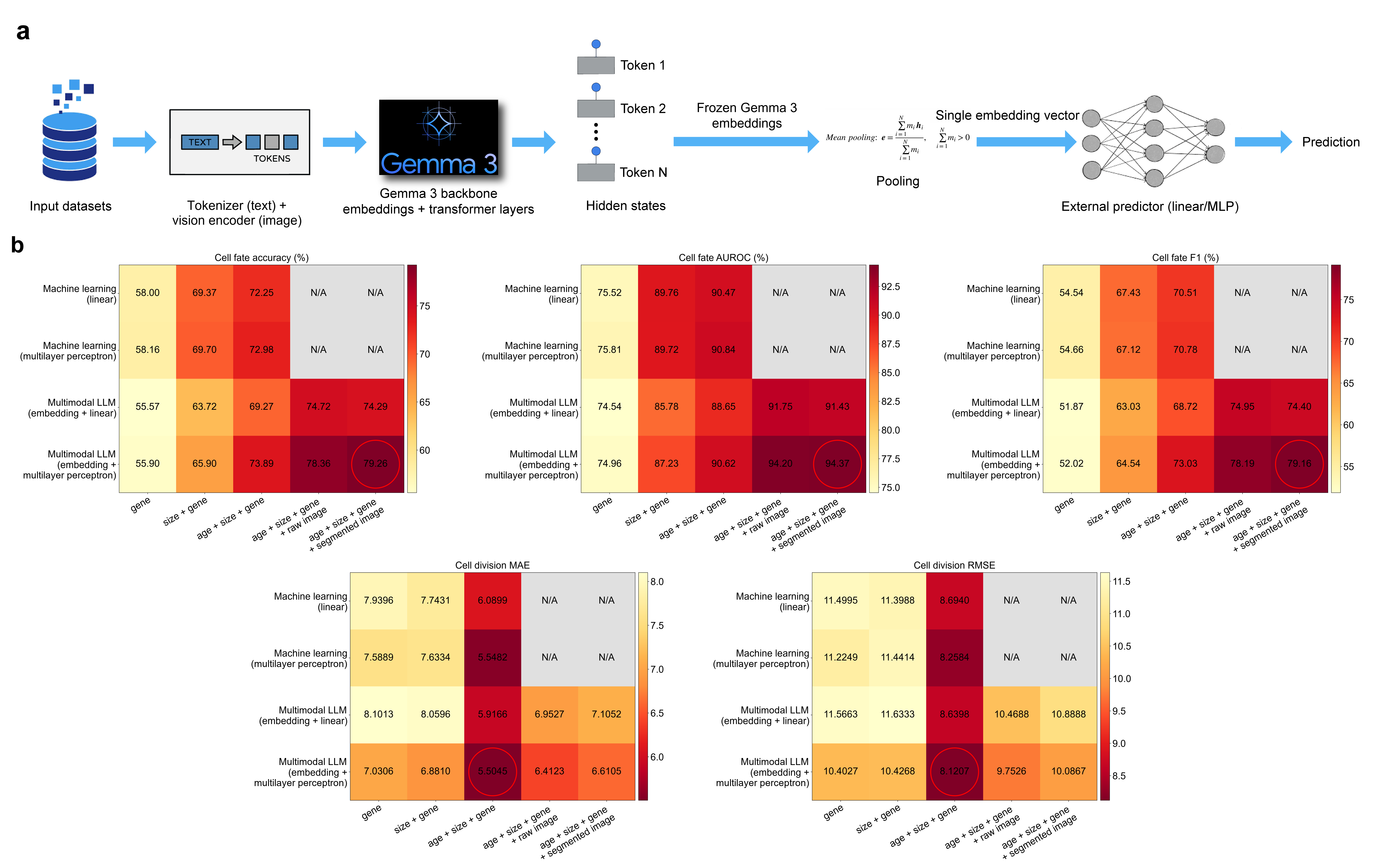}
\caption{\textbf{Model comparison and selection.}
\textbf{a,} Overview of the prediction pipeline. Serialized text inputs were tokenized and passed through the Gemma~3 backbone to produce token-level hidden states; in image-based settings, the image slice from the last input time point was additionally encoded by the model's vision encoder, and its tokens were placed before the text tokens (not drawn). The hidden states were aggregated by masked mean pooling into a single embedding vector per sample, which was used by an external predictor implemented as either a linear model or a multilayer perceptron (MLP). The Gemma~3 backbone was kept frozen.
\textbf{b,} Performance across model classes and input feature combinations for cell fate prediction (accuracy, weighted one-vs-rest AUROC and weighted F1 score; top) and cell division prediction (mean absolute error (MAE) and root mean squared error (RMSE); bottom). Rows compare conventional machine learning models and embedding models based on the multimodal large language model (labeled ``Multimodal LLM''), each paired with either a linear or an MLP predictor. All models receive the same 5-time-point input windows; conventional models use the concatenated measurements (Methods). Columns denote input feature combinations, from gene-only inputs to combinations that additionally include size, age and image information. N/A (gray) marks image-based settings, which are reported only for the embedding models because the conventional baselines here were given structured measurements only. Red circles mark the numerically best value for each metric. Values are means across 5 train--test splits.}
\label{fig:model_compare}
\end{figure*}

We first compared frozen Gemma~3 embeddings with conventional machine learning baselines across input feature combinations (Fig.~\ref{fig:model_compare}). In the language-model branch, each serialized input sample, with its image where applicable, was tokenized and processed by the frozen Gemma~3 backbone, and the token-level hidden states were aggregated by masked mean pooling into a single embedding vector (Fig.~\ref{fig:model_compare}a). This pooled representation was passed to an external predictor implemented as either a linear model or a multilayer perceptron (MLP). In parallel, we trained conventional machine learning models with the same two predictor types directly on the structured features of the same 5-time-point input windows (Methods). This setup allowed us to separate the contributions of the representation, the feature combination and the downstream predictor.

For cell fate prediction, we used accuracy, the fraction of test windows assigned to the correct fate, as the primary metric and report weighted AUROC and F1 score as complementary metrics (Fig.~\ref{fig:model_compare}b, top). The contribution of the representation depended on the input features. With gene-only and with size and gene inputs, the conventional baselines were more accurate than the embedding models (accuracy 58.16\% versus 55.90\% and 69.70\% versus 65.90\% for the MLP predictors). When age was also included, the embedding + MLP model achieved slightly higher accuracy than the best conventional baseline (73.89\% versus 72.98\%), as well as a higher weighted F1 score (73.03\% versus 70.78\%), with similar weighted AUROC (90.62\% versus 90.84\%); these differences are on the order of the variation across seeds (s.d. of about 0.8--1.3 percentage points). Macro-averaged scores, which weight the rare death and germline classes equally with the abundant classes, favored the embedding model more clearly, for both F1 (65.89\% versus 59.35\%) and AUROC (91.78\% versus 88.18\%). With structured inputs alone, the language-model representation therefore offered at most a modest advantage over conventional models. Adding an image to the input of the embedding model gave substantial further gains. The highest mean scores in Fig.~\ref{fig:model_compare}b were obtained by the embedding + MLP model with age, size, gene and segmented-image inputs (accuracy 79.26\%, weighted AUROC 94.37\%, weighted F1 79.16\% and macro F1 67.18\%), closely followed by raw-membrane inputs (accuracy 78.36\%, weighted AUROC 94.20\% and weighted F1 78.19\%). Because the conventional baselines received no images, this gain is measured within the embedding pipeline only (see Limitations). Across all feature combinations, the MLP predictor outperformed the linear predictor on language-model embeddings.

For cell division prediction, conventional and embedding-based models performed comparably (Fig.~\ref{fig:model_compare}b, bottom). With age, size and gene inputs, the embedding + MLP model (MAE 5.50 time points, about 8~min; RMSE 8.12) was on par with the conventional MLP baseline (MAE 5.55, RMSE 8.26) and better than the conventional linear baseline (MAE 6.09, RMSE 8.69); the difference between the two MLP models was far smaller than the variation across seeds (s.d. of RMSE 1.9--2.3).

On the basis of this comparison, we used the embedding + MLP architecture as the default downstream design for subsequent experiments. It was the best of the embedding-based configurations for both tasks, and it accepts image inputs through the same interface as text, which improved cell fate prediction.

\subsection*{Cell fate prediction}

Can a short window of a cell's history reveal its terminal fate? We posed this as a seven-class classification task, in which the model receives five consecutive observations of a cell and predicts the cell's terminal fate class (Fig.~\ref{fig:cellfate}a). Because input windows were drawn from throughout each cell's observed lifetime, this task measures fate classification from short cellular histories rather than prediction strictly before fate specification. Metrics were computed over windows, so long-lived cells, which contribute more windows, carry more weight than short-lived ones; for seed 42, the 7,468 test windows came from 150 test cells.

\begin{figure*}[!tbp]
\centering
\includegraphics[width=\textwidth,height=0.72\textheight,keepaspectratio]{plots/cellfate.png}
\caption{\textbf{Cell fate prediction during \emph{C.~elegans} embryogenesis.}
\textbf{a,} Cell fate prediction task: from a window of 5 consecutive time points, the model predicts one of seven terminal fates (germline, skin, muscle, intestine, pharynx, death and neuron); cells A and B illustrate skin and muscle fates.
\textbf{b--d,} Embedding + MLP model with age, size, gene and segmented-image inputs on one train--test split (seed 42). \textbf{b,} Number of test windows, per-class accuracy (recall, the fraction of a class's test windows assigned to that class) and one-vs-rest AUROC per class; values of recall above 70\% and AUROC above 90\% are shown in red. \textbf{c,} Predicted and ground-truth window counts per class. \textbf{d,} Confusion matrix (rows, ground truth; columns, prediction).
\textbf{e,} Feature ablation: accuracy and AUROC for gene-only inputs and for combinations adding size, age, and raw or segmented images. Error bars, s.d. across 5 random seeds.
\textbf{f,} Accuracy and AUROC versus the number of input genes. For each panel size below 412 genes, five random gene subsets were evaluated on one train--test split (seed 42), and the shaded area shows the s.d. across subsets; the 412-gene point is the main result, with s.d. across 5 train--test splits (Methods).
\textbf{g,} Accuracy and AUROC versus the number of input time points, on the matched input-length dataset (Methods); shaded area, s.d. across 5 random seeds.}
\label{fig:cellfate}
\end{figure*}

Using the best-performing configuration (embedding + MLP with age, size, gene and segmented-image inputs; seed 42), performance was strong for the major fate classes but varied by class (Fig.~\ref{fig:cellfate}b). Intestine (recall 91.11\%), neuron (81.60\%) and muscle (80.50\%) windows were classified most accurately, followed by skin (73.33\%) and pharynx (72.38\%). The two rarest classes were the most difficult: the model assigned the death label to 34 of 94 death windows from 9 cells (36.17\%) and the germline label to 10 of the 46 windows from the single germline test cell, P4 (21.74\%). AUROC nevertheless remained high across classes, from 87.28\% for death to 99.81\% for intestine, and reached 98.96\% for germline. This indicates that the model ranked windows of the rare classes well, even though they were often not assigned to the correct class. Consistent with this interpretation, predicted class counts closely matched the ground truth for the abundant classes, whereas germline was strongly underpredicted (12 predicted versus 46 true windows) and muscle was overpredicted (Fig.~\ref{fig:cellfate}c,d).

The confusion matrix shows that errors were structured rather than uniformly distributed (Fig.~\ref{fig:cellfate}d) and that several of the largest error types involve fates with close lineage relationships. All 46 germline test windows came from the germline precursor P4, and 33 of them were classified as muscle. In the \emph{C.~elegans} lineage, P4 and the D blastomere are sisters, born from the division of P3, and D gives rise exclusively to body wall muscle \cite{Sulston1983} (Fig.~\ref{fig:framework}d). Similarly, more than half of the death windows (52 of 94) were predicted as neuron, consistent with the lineage tree, in which most programmed cell deaths occur within AB sublineages that predominantly generate neurons (Fig.~\ref{fig:framework}d) \cite{Sulston1983}. These patterns are consistent with the hypothesis that the learned representation partly reflects lineage-related similarity between cells; testing this directly will require analyzing the lineage origins of individual misclassified cells.

Fate accuracy increased as size, age and image information were added to the gene-expression input (Fig.~\ref{fig:cellfate}e). Gene-only inputs gave the weakest performance (accuracy 55.9\%, AUROC 75.0\%). Adding cell size improved performance (65.9\%, 87.2\%), and further adding cell age gave additional gains (73.9\%, 90.6\%). Adding an image improved performance further, with raw-image inputs reaching 78.4\% and 94.2\%, and segmented-image inputs giving the strongest results (79.3\%, 94.4\%). When the test windows of one split were grouped by developmental stage, the gain from images was concentrated in late windows: accuracy there rose from 68.6\% without an image to 76.2\% with raw and 75.7\% with segmented images, whereas accuracy on early and middle windows changed by at most 2 percentage points (Supplementary Table~\ref{supp:stage_acc}). Terminal fate was thus inferred most accurately when molecular, morphological, temporal and image-derived information were combined.

Performance also depended on the size of the gene panel and the length of the temporal context. With cell size and age retained, panels of 2--10 genes gave an accuracy of about 66\% and an AUROC of about 87\%. Performance increased once 20 or more genes were included and reached an accuracy of 73.9\% and an AUROC of 90.6\% with all 412 genes (Fig.~\ref{fig:cellfate}f). Increasing the number of input time points from 1 to 10 also improved performance, raising accuracy from 69.6\% to 74.4\% and AUROC from 88.8\% to 91.3\% (Fig.~\ref{fig:cellfate}g). This analysis used a matched dataset in which all input lengths share the same cells and window endpoints (prediction targets; Methods), so its values differ slightly from those of the main analysis (accuracy 72.4\% versus 73.9\% with 5 input time points). Richer molecular inputs and a longer history both helped.

\subsection*{Cell division prediction}

\begin{figure*}[!tbp]
\centering
\includegraphics[width=1.0\textwidth]{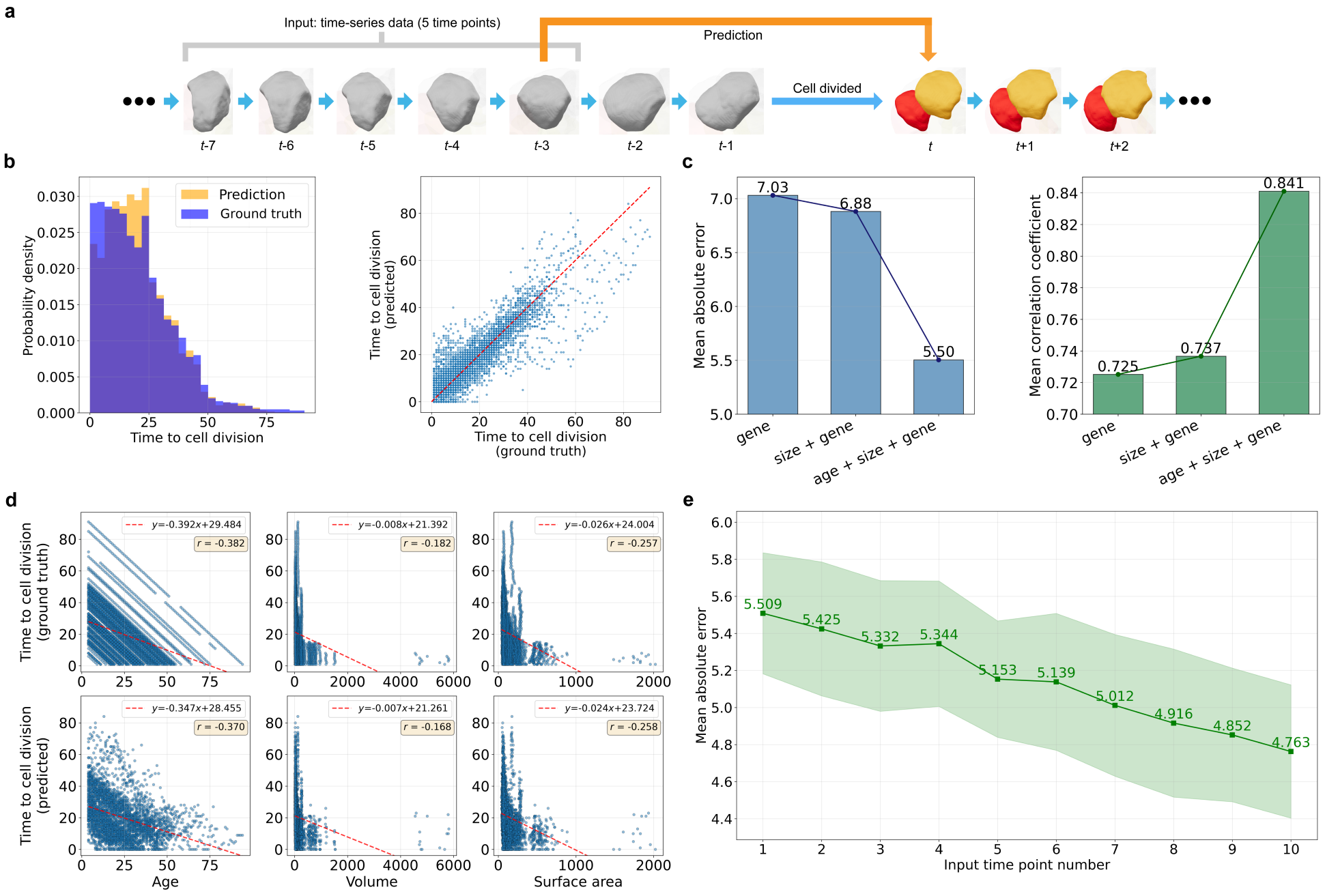}
\caption{\textbf{Cell division prediction during \emph{C.~elegans} embryogenesis.}
\textbf{a,} Overview of the cell division prediction task. Given a window of 5 consecutive time points, the model predicts the number of time points from the last input time point to the next division of the cell.
\textbf{b,} Test-set comparison between predicted and ground-truth division times for the embedding + MLP model with age, size and gene inputs on one train--test split (seed 42). Left, distributions of predicted and ground-truth times to division. Right, predicted versus ground-truth times to division; the dashed red line indicates the identity line.
\textbf{c,} Feature ablation. MAE (left) and mean correlation coefficient between predicted and ground-truth division times (right) for gene-only inputs and for combinations that add size and age.
\textbf{d,} Dependence of the time to division on cell age, volume and surface area in the ground truth (top) and in model predictions (bottom), for the same model and split as in \textbf{b}; volume is in \textmu m\textsuperscript{3}, surface area in \textmu m\textsuperscript{2}, and age and time to division in time points. Dashed red lines show linear fits; \(r\) denotes the Pearson correlation coefficient across test windows. Overlapping windows from the same cell are not independent, so no \(p\)-values are reported.
\textbf{e,} Effect of the number of input time points on MAE, evaluated on the matched input-length dataset, in which all input lengths share the same cells and window endpoints (Methods). The shaded area indicates s.d. across 5 random seeds.}
\label{fig:division_time}
\end{figure*}

To test whether the same representations also capture cell-cycle progression, we posed cell division prediction as a regression task, in which the model receives five consecutive observations of a cell and predicts the number of time points from the last input time point to the cell's next division (Fig.~\ref{fig:division_time}a). Only cells with an observed subsequent division contribute to this task; for seed 42, the test set comprised 3,947 windows from 124 cells.

The predicted division times broadly followed the ground-truth distribution, although predictions were more concentrated between approximately 15 and 25 time points than the observed values (Fig.~\ref{fig:division_time}b, left). Predicted and observed division times were strongly positively related (Fig.~\ref{fig:division_time}b, right). Dispersion increased for larger division times, and cases with very long ground-truth times to division (above approximately 60 time points) were mostly underestimated, so long-horizon predictions remained the most difficult.

In the feature ablation, cell age contributed most (Fig.~\ref{fig:division_time}c). Gene-only inputs again gave the weakest performance (MAE 7.03; mean correlation coefficient 0.725). Adding cell size led to a modest improvement (MAE 6.88; correlation 0.737). Adding cell age as well produced the largest gain (MAE 5.50; correlation 0.841). Division timing is therefore not captured well by molecular information alone and depends strongly on the cell's temporal state.

We next compared the dependence of division time on key cellular features in the ground truth and in the predictions (Fig.~\ref{fig:division_time}d). In the ground truth of the split shown in Fig.~\ref{fig:division_time}b, time to division was negatively correlated with age (\(r=-0.382\)), volume (\(r=-0.182\)) and surface area (\(r=-0.257\)). Because age and the remaining time to division of a cell sum to its cell-cycle length, the age panel shows parallel diagonal stripes, each corresponding to one cell-cycle length.

The predictions reproduced these feature dependencies closely, with correlations of \(r=-0.370\) for age, \(r=-0.168\) for volume and \(r=-0.258\) for surface area, and fitted slopes similar to those of the ground truth. However, the discrete stripe structure of the age relationship was replaced by a continuous cloud of points, indicating that the model captures a smoothed approximation of the underlying cell-cycle-length structure rather than recovering it exactly.

A longer input window also helped: MAE decreased from 5.51 time points for a single input time point to 4.76 for ten input time points (Fig.~\ref{fig:division_time}e). On the matched input-length dataset, the MAE with 5 input time points was 5.15, compared with 5.50 in the main analysis.

\subsection*{Time-series prediction}

\begin{figure*}[!tbp]
\centering
\includegraphics[width=1.0\textwidth]{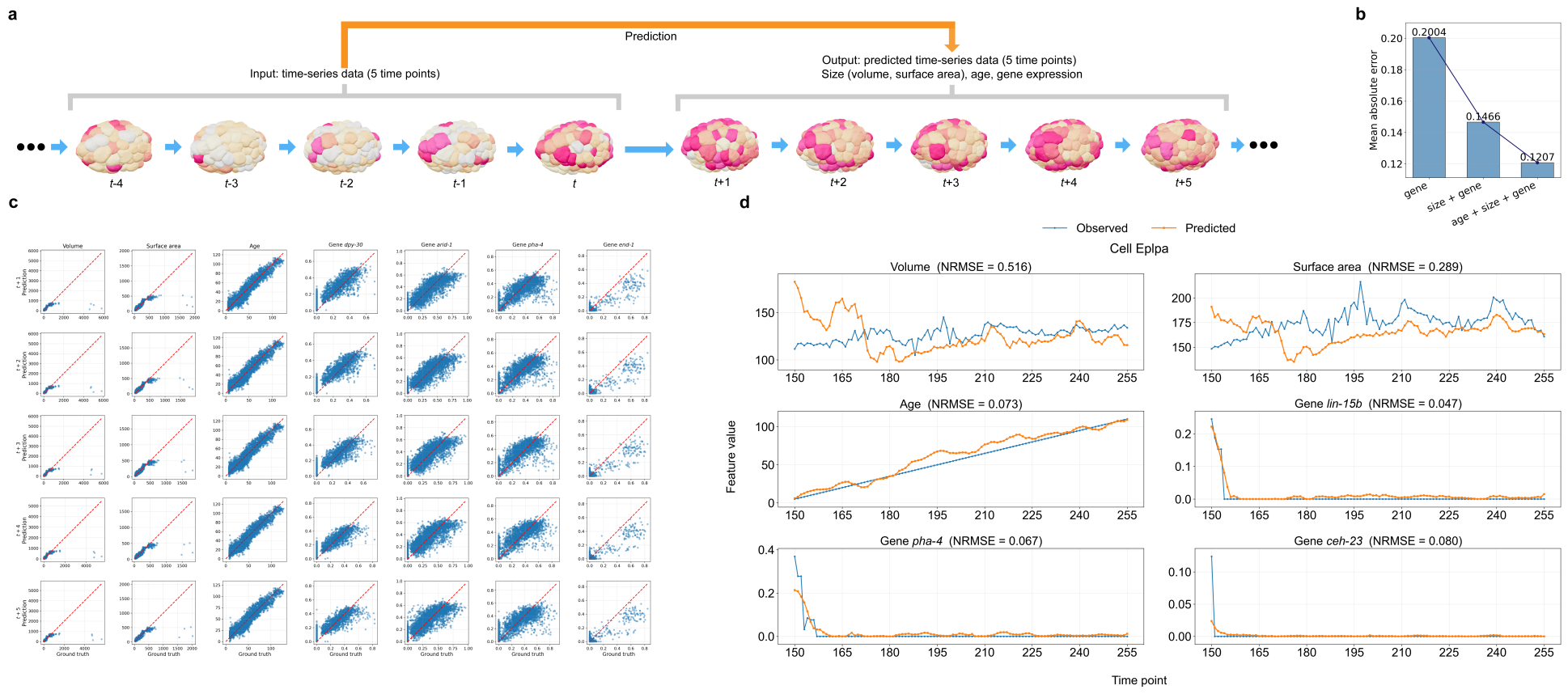}
\caption{\textbf{Time-series prediction during \emph{C.~elegans} embryogenesis.}
\textbf{a,} Overview of the time-series prediction task. Given 5 input time points, the model predicts the subsequent 5 time points, including cell size (volume and surface area), cell age and gene expression.
\textbf{b,} Feature ablation. Pooled MAE averaged across all 415 predicted features, 5 forecast time points and 5 random seeds, for gene-only inputs and for combinations that add size and age.
\textbf{c,} Predicted versus ground-truth values of the embedding + MLP model with all input features on one train--test split (seed 42), for volume, surface area, age and four representative genes (\textit{dpy-30}, \textit{arid-1}, \textit{pha-4} and \textit{end-1}). Rows correspond to forecast horizons \(t{+}1\) to \(t{+}5\); dashed red lines indicate the identity line. Volume is in \textmu m\textsuperscript{3}, surface area in \textmu m\textsuperscript{2}, age in time points and gene expression on the normalized 0--1 scale.
\textbf{d,} Observed (blue) and predicted (orange) trajectories over the lifetime of a single cell (cell Eplpa) for volume, surface area, age and three genes (\textit{lin-15b}, \textit{pha-4} and \textit{ceh-23}). Overlapping five-step forecasts for this cell were stitched together by averaging all predictions made for the same time point. NRMSE, root mean squared error divided by the range of the observed values (lower is better); periods with zero expression are included. The cell belongs to the test set of the split shown in \textbf{c}. The cell and its three genes were selected as the best-matching test-set examples by an absolute similarity score between predicted and observed trajectories (Methods), so panel \textbf{d} illustrates a favorable case; this selection did not affect quantitative evaluation.}
\label{fig:timeseries}
\end{figure*}

Finally, we tested whether the embeddings can forecast a cell's measurements over several future time points. We formulated time-series prediction as a multioutput regression task, in which the model receives 5 input time points and predicts the subsequent 5 time points, including cell age, cell size and the expression of 412 genes (Fig.~\ref{fig:timeseries}a). As for the other tasks, adding cell size and age to gene-only inputs reduced the pooled MAE from 0.2004 to 0.1466 and then to 0.1207 (Fig.~\ref{fig:timeseries}b). However, the pooled MAE is dominated by volume and surface area (about 80\% of the error of the model with all input features; Methods), and in every ablation setting the removed features still had to be predicted. These reductions therefore most likely reflect better forecasts of the newly observed features, whose next values follow closely from their current values, rather than better gene-expression forecasts.

At the level of individual features, age forecasts lay close to the identity line at all horizons, whereas volume and surface area were predicted well for typical cells but strongly underestimated for the few cells with very large values (Fig.~\ref{fig:timeseries}c). Gene-level forecasts were more variable. Some genes showed a clear positive relationship between predicted and observed expression, but predictions were compressed toward intermediate values, and sparsely expressed genes such as \textit{end-1} were captured poorly. For the best-matching test-set cell (Eplpa) followed over its lifetime, the stitched forecasts tracked the age trajectory closely (NRMSE 0.073) and captured the early decline of \textit{lin-15b}, \textit{pha-4} and \textit{ceh-23} expression to near zero (NRMSE 0.047--0.080), although these low values partly reflect the long periods of zero expression. Volume and surface area were predicted less accurately (NRMSE 0.516 and 0.289), with the largest deviations early in the cell's lifetime (Fig.~\ref{fig:timeseries}d). We compare these forecasts with a conventional baseline in the Discussion.

\FloatBarrier

\section*{Discussion}

\subsection*{Principal findings}

In this work, we introduced \textit{CellDev-LLM} and asked whether representations from a multimodal large language model support the prediction of cellular dynamics during \emph{C.~elegans} embryogenesis. Without any adaptation of the backbone, frozen Gemma~3 embeddings with a shallow MLP performed comparably to conventional baselines given the same measurements and input window: for fate prediction they gave slightly higher accuracy and weighted F1 score with similar weighted AUROC, and for division prediction they gave similar errors while reproducing the main feature dependencies of division timing. Adding a segmented image gave the highest fate accuracy, raising it from 73.9\% to 79.3\%, although adding cell size and then age to gene expression produced larger increments (10.0 and 8.0 percentage points, versus 5.4 for the image). A general-purpose multimodal model therefore captures biologically informative structure from serialized cellular histories and images. For multistep forecasting, however, a conventional baseline performed better, so the framework is currently best suited to discrete or scalar developmental outcomes rather than to high-dimensional numerical trajectories.

Predictive performance depended strongly on the type and richness of the input representation. For both cell fate and division prediction, gene-only inputs were consistently weaker than combinations that included cell size and age, and longer input windows improved performance. The specific contributions differed between tasks. Cell age was the most informative addition for division timing, whereas image-derived inputs improved fate prediction but degraded division-time prediction. The importance of age is intuitive, because age and time to division within a cell cycle sum to that cycle's length. It is also biologically plausible, because embryonic cell-cycle length in \emph{C.~elegans} is largely determined by lineage and fate \cite{Bao2008,Ho2015} and scales with cell size \cite{Arata2015}. When the test windows of one split were grouped by developmental stage, the image gain for fate prediction came mainly from late windows, where segmented images raised accuracy from 68.6\% to 75.7\%, while early and middle windows changed little. Whether this gain reflects cell shape, spatial context or differences in the fates represented at later stages remains open, and because it was observed on a single split, it should be confirmed across splits and embryos.

Several frequent fate errors involved closely related lineages. The model classified 33 of the 46 windows of the single germline test cell, P4, as muscle, the fate of its sister lineage D, and assigned more than half of the death windows to neuron, the main fate of the AB sublineages in which most programmed cell deaths occur \cite{Sulston1983}. One hypothesis, which remains to be tested at the level of individual samples, is that the learned representation organizes cells partly according to developmental history. At the same time, such representations may struggle to separate closely related fates when the input window ends before the relevant fate-specifying events.

More broadly, our study extends a growing line of work showing that foundation models, including general-purpose LLMs, can provide transferable representations for biological prediction \cite{Theodoris2023,Cui2024,Hao2024,Levine2024,ChenZou2025GenePT}. Like \textit{GenePT}, which derives cell representations from language-model embeddings of textual gene descriptions \cite{ChenZou2025GenePT}, our approach combines frozen language-model embeddings with lightweight predictors, but what is embedded is each cell's time-resolved history of molecular and morphological measurements, optionally with an image, within a developing embryo. Domain-specific cell language models take a complementary route: \textit{CellGemma}, for example, represents each cell as a rank-ordered sequence of dedicated gene tokens and predicts its transcriptional response to perturbations \cite{CellGemma2026}. \textit{CellGemma} was developed for human gene-expression data, so applying it to our dataset would require adapting its gene vocabulary to \emph{C.~elegans} and incorporating morphology; combining such molecular representations with time-resolved morphology is a natural extension. Our results also add to evidence that simple predictors given matched inputs remain strong baselines for foundation-model representations \cite{Kedzierska2025,AhlmannEltze2025,Tan2024}.

\subsection*{Limitations}

Several limitations are important for interpreting these results. First, all experiments used a single \emph{C.~elegans} embryo, with train--test splits at the level of individual cells, and the gene-expression values are population-averaged reporter profiles assigned by cell identity \cite{Guan2025CMap} rather than measurements from the imaged embryo. The invariant lineage and precise annotation of \emph{C.~elegans} \cite{Sulston1983,Cao2020CShaper,Guan2025CMap} make it an ideal benchmark, but performance may be optimistic for unseen embryos, lineages or organisms with more variable development. In addition, model configurations were compared on the test splits (Methods), so their numerical ranking, including the best observed scores, should be regarded as exploratory; the five splits describe variation across held-out cells of one embryo, and we did not test for statistical equivalence between models. Per-class estimates for rare fates rest on few test cells, with a single germline cell per split.

The image comparison, moreover, is confined to the embedding pipeline. The conventional baselines reported here received structured measurements only, so our results do not separate the contribution of the multimodal representation from that of the information contained in the image itself. Each slice shows the target cell together with neighboring cells and, for small cells, the embryo boundary (Methods), so the image may convey the cell's position within the embryo as well as its own morphology. Fixed colors in the segmentation masks could also provide identity cues, because a test cell's slice can show neighboring cells that also appeared in training images. Raw-membrane slices, which contain no such colors, nonetheless raised mean fate accuracy from 73.9\% to 78.4\%, close to the 79.3\% obtained with segmented slices, and gave a similar late-stage gain on the split examined by stage (76.2\% versus 75.7\%). Image-aware conventional baselines given the same slices, and single-cell masked crops that remove the surrounding context, are needed to resolve these contributions.

With structured inputs alone, conventional baselines given the same input window matched the language-model-based approach for cell fate and division prediction and outperformed it for multistep forecasting. For time-series prediction, ridge regression on the concatenated input features reached a pooled MAE of 0.0354, compared with 0.1207 for the embedding + MLP model. Because age increases by one at each time point, the baseline predicted future age almost exactly (MAE below 0.01 versus 4.0 time points); integer rounding of its age predictions, which was not applied to the embedding model, widened this gap (Methods). The baseline also had lower errors for volume (MAE 3.7 versus 21.4) and surface area (MAE 5.6 versus 18.6), and its MAE averaged over the 412 genes alone was also lower (0.013 versus 0.015). This result is consistent with recent benchmarks showing that pretrained language models often provide limited benefit over simpler models for numerical time-series forecasting \cite{Tan2024}, and we therefore regard multistep forecasting as an open challenge for this framework. One possible explanation, which we did not test directly, is that serializing numerical measurements as decimal text is an inefficient representation for precise numerical regression \cite{Tan2024}; future work could test whether a time-series-specific encoding, such as the scaled and quantized representation used by \textit{Chronos} \cite{Ansari2024Chronos}, improves numerical forecasts. Finally, the internal basis of the predictions remains only partially understood, and analyzing the embedding geometry will help establish which developmental features the representation encodes.

\subsection*{Outlook}

The framework accepts several modalities through one input interface, and the same frozen backbone served both classification and regression. The input is also serialized text rather than a fixed feature vector, so missing measurements can be omitted and gene panels, window lengths or annotations such as lineage names can vary without redesigning the model, although we did not test this here. Because current multimodal models accept multiple images and long contexts \cite{GemmaTeam2025,GemmaTeam2026}, sequences of slices could replace the single slice used here and show how a cell's shape changes, which is a natural test of the late-stage image gain. We used a frozen 4-billion-parameter model because larger variants and full fine-tuning exceeded our GPU memory and parameter-efficient fine-tuning \cite{Hu2022LoRA} could not be optimized systematically; our results are therefore a starting point rather than an upper limit, and newer models \cite{GemmaTeam2026} can be evaluated by re-extracting the embeddings.

The most direct next experiment is to hold out whole embryos. CMOS provides morphology for eight wild-type embryos \cite{CMOS_CityU,Guan2025CMap}, so training on some embryos and testing on others would show whether the representations generalize beyond the cells of a single specimen. The structured inputs describe only the target cell, although the image slices also show its neighbors; adding the measured cell--cell contacts recorded in the data \cite{Cao2020CShaper,Guan2025CMap} would test whether explicit information about neighbors helps with rare fates and long-horizon division timing. Multimodal lineage tracing \cite{jindal2024celltagmulti} and foundation models spanning spatial, single-cell and visual--omics data \cite{Tejada-Lapuerta2025,Chen2025} suggest that serialized inputs could also combine such measurements with images of the same cells, although whether this improves prediction remains to be tested. Longer term, we aim to move from short-horizon prediction toward developmental simulation \cite{Bunne2024}: predicting further ahead, conditioning on perturbations and modeling interacting cells rather than each cell in isolation.

\bibliography{references}

\section*{Methods}

\subsection*{Data source}

We used cellular morphology and gene-expression data from the CMOS (Cellular Morphology of \emph{Caenorhabditis elegans} Embryo) database hosted by the City University of Hong Kong \cite{CMOS_CityU}, which is based on whole-embryo, cell-resolved morphological maps of \emph{C.~elegans} embryogenesis \cite{Cao2020CShaper,Guan2025CMap}. CMOS provides three-dimensional cell shapes, derived geometric features such as volume, surface area and cell--cell contact area, lineage-resolved cell identities and fate annotations, and cell-resolved expression profiles for 412 genes. Morphology was obtained from eight wild-type embryos imaged at intervals of approximately 1.5 minutes from no later than the 4-cell stage to at least the 550-cell stage \cite{CMOS_CityU,Guan2025CMap}. The gene-expression profiles were not measured in these eight embryos. Instead, reporter-based lineal expression profiles from 1,044 separate embryos were averaged where several profiles existed for the same gene, construct type and literature source, linearly normalized to the range 0--1 and superimposed on the lineage and morphology of each of the eight embryos by proportionally fitting their developmental paces \cite{Guan2025CMap}. All experiments in this study used a single embryo (CMOS sample WT\_Sample1), with 255 time points from the 2-cell stage onwards. The gene-expression values in our data are therefore population-averaged profiles assigned by cell identity rather than measurements from the imaged embryo.

\subsection*{Dataset construction}

We constructed each task dataset from per-cell JSON records collected while the cell was alive. At each time point, we extracted cell volume (in \textmu m\textsuperscript{3}), surface area (in \textmu m\textsuperscript{2}), age (time points since the cell's birth) and gene-expression values. CMOS provides expression from promoter and protein reporters \cite{Murray2012,Ma2021}; for the 83 genes available in both forms, the promoter value was used, and for the remaining genes the single available value was used. A time point was considered valid only when both volume and surface area were present and nonzero. For all text-based datasets, each valid time point was serialized as a structured string of the form
\begin{center}
\texttt{Time\_t: volume=..., surface\_area=..., age=..., gene\_g=..., ...}
\end{center}
with age represented as an integer, geometric features formatted to four decimal places, and zero-valued genes omitted from the serialized text.

We used sliding windows of length $L_{\text{in}}$ for the input sequence and, where applicable, $L_{\text{out}}$ future time points for supervision. Unless otherwise stated, we used $L_{\text{in}} = 5$ and $L_{\text{out}} = 5$.

Task-specific datasets were defined as follows.

\begin{itemize}
    \item \emph{Cell fate prediction}.
    For each valid input window of length $L_{\text{in}}$, the target label was the terminal fate assigned to the cell at the last input time point. Windows labeled as \texttt{Unspecified}, \texttt{Other} or \texttt{Unknown}, as well as windows without a fate label, were discarded to reduce ambiguity and label noise. The remaining seven classes were germline, skin, muscle, intestine, pharynx, death and neuron. The input consisted of the $L_{\text{in}}$ serialized time points, and the output was a discrete fate label.

    \item \emph{Cell division prediction}.
    Using a lineage table, we identified each parent cell's two children and recorded the first observed time point for each child. The division time of the parent cell was defined as the minimum of these two times. We then constructed windows of $L_{\text{in}}$ valid input time points whose final time point $t_{\mathrm{now}}$ satisfied $t_{\mathrm{now}} < t_{\mathrm{division}}$, and assigned the scalar target
    \[
    y = t_{\mathrm{division}} - t_{\mathrm{now}} .
    \]
    The input consisted of the $L_{\text{in}}$ serialized time points, and the output was the number of time points to the next division event. Cells without an observed division (for example, cells that undergo programmed cell death or do not divide before the end of the recording) were therefore not included in this task.

    \item \emph{Time-series prediction}.
    We retained only windows for which all $L_{\text{in}}$ input time points and all $L_{\text{out}}$ future time points were valid. The input consisted of the concatenation of the $L_{\text{in}}$ serialized time points. The next $L_{\text{out}}$ time points of the same cell were stored in the same serialized format and parsed into a numerical target of 415 features per time point, in the order \([\text{volume}, \text{surface\_area}, \text{age}, \text{genes}]\), with zeros restored for omitted genes.
\end{itemize}

For image-based datasets, we used the same underlying textual serialization but additionally stored image paths for each input time point. For each cell and time point, the central 2D slice chosen during slice extraction (Additional information) was looked up, and raw-membrane and segmentation image paths were recorded when available. Only the slice from the last input time point was given to the model (see Embedding extraction and downstream predictors).

\subsection*{Train--test splits}

We generated 5 independent train--test splits using random seeds $\{42, 43, 44, 45, 46\}$. All splits were performed at the \emph{cell level}, where each cell was identified by a unique \((\text{sample}, \text{cell})\) pair, thereby preventing the same cell from appearing in both the training and test sets within a given seed.

Because the three prediction tasks impose different structural constraints, we used two splitting strategies.

\begin{itemize}
    \item \emph{Stratified split for cell fate prediction.}
    For cell fate prediction, cells were grouped by terminal fate category and split independently within each class to preserve class representation in both the training and test sets. When a class contained only one cell, that cell was assigned to the training set. When a class contained two cells, a 1/1 split was used. Otherwise, an 80/20 split was applied within that class. Because only three cells in the fate dataset carried the germline label (P4, Z2 and Z3), each test split contained a single germline cell. Each test split contained 150 distinct cells, with many overlapping windows per cell (7,468 test windows for seed 42); for seed 42, the test cells comprised 9 death, 1 germline, 8 intestine, 29 muscle, 58 neuron, 21 pharynx and 24 skin cells.

    \item \emph{Unified split for cell division and time-series prediction.}
    We first identified all cells with at least one valid input window of \(L_{\text{in}}\) time points. An 80/20 train--test split was then performed at the cell level, and the resulting split was reused for both cell division prediction and time-series prediction within the same seed. Cells used by both tasks were therefore always on the same side of the split; each task then retained only its own eligible windows, so the two tasks' test sets were not identical. For seed 42, the cell division test set comprised 3,947 windows from 124 cells.
\end{itemize}

\subsection*{Input-length analysis}

To assess the effect of temporal context (Figs.~\ref{fig:cellfate}g and~\ref{fig:division_time}e), we constructed separate datasets for input lengths \(L_{\text{in}} = 1, \ldots, 10\) from the age + size + gene text inputs. Only cells with at least one window of 10 consecutive valid time points were included. For each of the 5 seeds, these cells were split 80/20 at the cell level (without fate stratification), so that every input length used the same training and test cells. Windows for all input lengths ended at the same time points and were retained only if the full 10-time-point span ending there was valid; for cell division prediction, windows also had to end before the division time. Every input length therefore had exactly the same prediction samples and targets and differed only in the amount of preceding history. Embeddings were extracted as described below, and linear and MLP predictors were trained with a fixed random state. For cell division prediction in this analysis, we fitted the regressors to unstandardized targets and left their predictions unrounded and unclipped. Because these datasets differ from the main datasets, absolute values in Figs.~\ref{fig:cellfate}g and~\ref{fig:division_time}e differ slightly from those obtained with \(L_{\text{in}} = 5\) elsewhere.

\subsection*{Embedding extraction and downstream predictors}

To evaluate the pretrained representation itself, we extracted fixed-length representations from a pretrained multimodal foundation model and trained lightweight downstream predictors on top of these frozen embeddings. This design isolated representation quality from end-to-end fine-tuning and allowed us to compare embedding-based predictors with conventional machine learning baselines.

We used the instruction-tuned vision--language variant of Gemma~3~4B (\texttt{gemma-3-4b-it}) \cite{GemmaTeam2025}, loaded through \texttt{AutoModelForCausalLM} together with its associated \texttt{AutoProcessor} in the Hugging Face \texttt{transformers} library (version 4.54). Image inputs had to pass through the processor (the code stops with an error otherwise), and raw-membrane and segmented inputs, which share identical text, gave different results, confirming that image content was encoded. The model was executed in \texttt{bfloat16} precision with SDPA attention. The serialized input window was provided as raw text, without an instruction prompt or chat template and without truncation, and samples were processed one at a time. For image-based datasets, only the 2D slice at the last input time point was used. It was converted to RGB and inserted as a single image before the serialized text, without center cropping or pan-and-scan, so that mean pooling covered both image and text tokens. If no explicit padding token was defined, the end-of-sequence token was used for padding.

Given an input sequence, we extracted the final-layer hidden states
\[
\mathbf{H} = (\mathbf{h}_1, \ldots, \mathbf{h}_N), \qquad \mathbf{h}_i \in \mathbb{R}^{d},
\]
where \(N\) is the number of tokens and \(d\) the hidden dimension, together with the attention mask \(\mathbf{m} \in \{0,1\}^{N}\). Token-level states were aggregated by masked mean pooling to obtain a single embedding vector
\[
\mathbf{e} = \frac{\sum_{i=1}^{N} m_i \mathbf{h}_i}{\sum_{i=1}^{N} m_i}.
\]
Embedding extraction was performed without gradient updates, and embeddings were cached separately for each task, split and seed.

On top of the frozen embeddings, we trained simple task-specific predictors using the training split of each seed. Input embeddings were standardized with \texttt{StandardScaler}. For regression tasks, targets were also standardized feature-wise and inverse-transformed after prediction.

For the downstream predictor, we used either:
\begin{itemize}
    \item a linear model: logistic regression for cell fate prediction and ridge regression for cell division prediction and time-series prediction; or
    \item a shallow MLP: a multilayer perceptron with a single hidden layer of 64 units, early stopping on 10\% of the training samples and \texttt{max\_iter}=500.
\end{itemize}
Logistic regression used \texttt{max\_iter}=1000 and ridge regression used \(\alpha=1\); no class weighting was applied.

For time-series prediction, the reported implementation used a single multioutput regressor to jointly predict all future output dimensions. Because the target combines variables on different scales, target standardization was especially important for this task.

After inverse transformation, we applied simple validity constraints to regression outputs. For cell division prediction, outputs were rounded to nonnegative integers and clipped to the range \([0,100]\). For time-series prediction, predicted volume and surface area were lower-bounded by 10, and predicted age and gene-expression values were clipped to be nonnegative.

\subsection*{Conventional machine learning baselines}

Conventional baselines were trained directly on the structured features of the same input windows and train--test splits used for the embedding models. For each of the \(L_{\text{in}}=5\) input time points, we extracted volume, surface area, age and the expression of all 412 genes, with a value of zero for genes omitted from the serialized text. These values were concatenated across time points, giving 2,075 features per sample. For the feature ablations, age (size + gene) or age, volume and surface area (gene only) were removed from every time point. Features were standardized with \texttt{StandardScaler} fitted on the training split. We used the same predictor types and hyperparameters as for the embedding models: logistic or ridge regression as linear models, and a single-hidden-layer MLP with 64 hidden units. For both regression tasks, targets were standardized and inverse-transformed after prediction, as for the embedding models; for time-series prediction, a single multioutput model predicted all future values. Regression outputs were subject to the same validity constraints as for the embedding models, except that predicted age in time-series prediction was additionally rounded to an integer. The conventional baselines were not given image inputs.

\subsection*{Feature ablations}

For the gene-only and size + gene settings (Figs.~\ref{fig:model_compare}b, \ref{fig:cellfate}e, \ref{fig:division_time}c and \ref{fig:timeseries}b), the removed features (age, or age, volume and surface area) were omitted from every input time point, while the prediction targets were unchanged; for time-series prediction, the targets always comprised all 415 features. The ablation datasets used the same windows and the same train--test splits as the main datasets, and embeddings and downstream predictors were obtained exactly as in the main analysis, including target standardization and output constraints for regression tasks. To assess the effect of the number of genes on cell fate prediction (Fig.~\ref{fig:cellfate}f), five random gene subsets of each size were evaluated on a single train--test split (seed 42); the 412-gene point is the main all-gene result (mean and s.d. across the 5 train--test splits).

\subsection*{Evaluation metrics and reporting}

Unless otherwise stated, all reported results are averaged over 5 random seeds. Model configurations were compared on the test splits; apart from the internal early-stopping split of the MLP heads, no validation set was used, so comparisons between configurations are exploratory.

For cell fate prediction, we treated the problem as multiclass classification and computed accuracy, macro-averaged and weighted F1, and macro-averaged and weighted one-vs-rest AUROC. We additionally computed per-class recall (the fraction of test windows of a class that were assigned to that class), F1 and one-vs-rest AUROC. Figures report overall accuracy, weighted F1 and weighted AUROC; macro-averaged scores for the main models are given in the text. All metrics were computed over test windows.

For cell division prediction, we treated the problem as regression and reported mean absolute error (MAE) and root mean squared error (RMSE), both in units of time points (one time point corresponds to approximately 1.5~min). In selected analyses, we also quantified the Pearson correlation between predicted and ground-truth division times and compared the dependence of predicted and observed division times on age, volume and surface area.

For time-series prediction, we treated the problem as multioutput regression over 5 future time points. Unless otherwise noted, the reported MAE is a pooled summary statistic computed across all predicted output dimensions, all 5 forecast horizons and all 5 random seeds. In the reported all-gene setting, this pooled metric covers 415 output features per time point, namely age, volume, surface area and 412 genes. The pooled MAE is computed on the original feature scales after inverse transformation and is averaged uniformly over features. Volume and surface area take values in the hundreds to thousands, whereas normalized gene expression lies between 0 and 1, so the pooled MAE is dominated by errors in volume and surface area; for the embedding + MLP model with all input features, these two features account for about 80\% of the pooled error. This quantity should therefore be interpreted as a global measure of forecasting quality rather than as a feature-specific biological statistic. For visualization, we also examined representative feature-level scatter plots and whole-lifetime trajectories of single cells. These trajectories were obtained by stitching together all overlapping five-step forecasts for a cell and averaging the predictions made for each time point. Agreement with the observed trajectory was summarized by the normalized root mean squared error (NRMSE), defined as the RMSE divided by the range of the observed values, with periods of zero expression included. The example in Fig.~\ref{fig:timeseries}d was selected among test-set cells using an absolute similarity score, \(S = \exp(-3\,\mathrm{RMSE}/s)\), where \(s = \max(Q_{75}(|y|),\, 2\,\mathrm{range}(y))\) scales the error to the observed trajectory \(y\), so that \(S = 1\) for identical trajectories. For each cell, genes whose observed expression was zero or constant throughout were excluded, the three genes with the highest \(S\) were retained, and cells were ranked by the average of the mean \(S\) for volume, surface area and age and the mean \(S\) for the three selected genes; periods of zero expression were included in all scores.

For all tasks, train--test performance was computed separately within each seed and then summarized across seeds as mean $\pm$ s.d. The one exception is the feature-level time-series MAEs of the embedding models (volume, surface area, age and the gene average quoted in the Discussion, and the share of the pooled error contributed by volume and surface area): for these, the absolute errors of each feature were pooled across all test windows, forecast horizons and seeds before averaging, so seeds with more test windows carry more weight. The pooled MAE of every model, and the feature-level MAEs of the conventional baselines, weight the five seeds equally.

\section*{Data availability}
The data used in this study are available from the corresponding authors upon reasonable request. The underlying morphology and gene-expression data are available through the CMOS database \cite{CMOS_CityU}.

\section*{Code availability}
Code used for data preprocessing, model training and evaluation is available at \url{https://github.com/JingfengPan/CellDev-LLM}.

\section*{Acknowledgements}
We thank Franziska Michor (Dana-Farber Cancer Institute) for supporting this project; the work was funded through her laboratory.

\section*{Author contributions}
J.P., M.S. and G.G. designed and implemented the framework and performed the experiments and analyses. J.P. wrote the manuscript. M.S. and G.G. revised the manuscript. All authors read and approved the final manuscript.

\section*{Competing interests}
The authors declare no competing interests.

\section*{Additional information}

\subsection*{Intermediate data representation}

We reorganized the raw CMOS records into an intermediate JSON representation in which each entry corresponds to one cell at one time point and holds its morphological measurements, gene-expression values, lineage annotations and cell--cell contacts (Supplementary Table~\ref{supp:json_schema}). Cells are indexed over a common timeline, and a lifecycle field records whether a cell is not yet born, alive, divided or dead, which kept lineage relationships continuous during preprocessing. This representation was not given to the models; the task datasets were built from its \emph{alive} records and serialized as described in Methods.

\begin{table}[!htbp]
\centering
\renewcommand{\tablename}{Supplementary Table}
\caption{Summary of fields in the intermediate JSON-based cell time-series representation. Each record corresponds to a single cell at a single developmental time point.}
\label{supp:json_schema}
\begin{tabular}{p{3cm} p{\dimexpr\linewidth-3cm-4\tabcolsep\relax}}
\toprule
\textbf{Field} & \textbf{Description} \\
\midrule
\texttt{lifecycle} &
Lifecycle state of the cell at the given time point. Possible values include \textit{unborn}, \textit{alive}, \textit{divided}, and \textit{dead}. \\

\texttt{age} &
Cell age measured relative to the birth time point. \\

\texttt{parent} &
Identifier of the parent cell from which the current cell originated. \\

\texttt{children} &
List of daughter cells produced after division. \\

\texttt{cell\_lineage} &
Lineage class of the cell, such as AB, MS, E, C, or D. \\

\texttt{cell\_fate} &
Annotated terminal or developmental fate label, including categories such as Pharynx, Muscle, Skin, Intestine, Neuron, Germline, Death, Other, or Unspecified. \\

\texttt{proteins} &
Dictionary mapping genes to quantitative protein-expression values at the given time point. \\

\texttt{promoters} &
Dictionary mapping genes to promoter-activity values at the given time point. \\

\texttt{surface\_area} &
Measured cell surface area (\textmu m\textsuperscript{2}). \\

\texttt{volume} &
Measured cell volume (\textmu m\textsuperscript{3}). \\

\texttt{neighbours} &
List of neighboring cells in physical contact with the current cell. \\

\texttt{contacting\_area} &
Dictionary mapping neighboring cells to the corresponding contact surface areas (\textmu m\textsuperscript{2}). \\
\bottomrule
\end{tabular}
\end{table}

\subsection*{Generation of image-based cell slices}

To construct image-based inputs, we extracted 2D slices from 3D raw-membrane and segmentation volumes for each cell and developmental time point. These volumes have an isotropic voxel size of approximately 0.18~\textmu m, obtained in CMOS by resampling the original images (0.09~\textmu m per pixel in \(x\) and \(y\), 0.42~\textmu m between focal planes) \cite{Guan2025CMap}. Slice extraction was performed along the z-axis. For each target cell, the central slice within its 3D extent was selected on the basis of the segmentation mask. The extracted slice was then cropped and resized so that the target cell was centered in a square 896 \(\times\) 896 image.

To maintain a consistent visual scale across cells and time points, we used a single scale factor, chosen so that the first detected cell at the first time point (2-cell stage) occupied approximately 80\% of the image extent. Because later cells are much smaller, each image shows the target cell together with many neighboring cells and, depending on the cell's location, the dark exterior of the embryo, so the image carries information about the cell's position within the embryo as well as its own shape. Raw-membrane slices were resized with bilinear interpolation, whereas segmentation slices were resized with nearest-neighbor interpolation. In both image types, a small yellow ``x'' marker was drawn at the centroid of the target cell to identify it among its neighbors. In segmented images, each cell's integer label was rendered with a fixed pseudorandom RGB color (black background), so a given cell has the same color in every image in which it appears, including images of test cells that show neighboring training cells. For each valid cell--time-point pair, both raw-membrane and segmentation image paths were stored and linked to the corresponding text-based record during dataset construction.

The extraction code can also produce labeled images in which cell names are overlaid; these were used only for visual inspection and were never given to the models.

\subsection*{Cell fate accuracy by developmental stage}

Because fate labels are assigned to every window of a cell's lifetime, windows from different stages of embryogenesis contribute to the reported accuracy in proportion to their number. To examine how accuracy depended on stage, we grouped the test windows of one train--test split (seed 42, the split shown in Fig.~\ref{fig:cellfate}b--d) by the time point of their last input observation into three equal intervals spanning the time range of the test windows (early, middle and late). Supplementary Table~\ref{supp:stage_acc} reports the accuracy within each interval. The early interval contains few windows, so its estimates are less precise than those of the other two intervals. Middle-stage windows were classified most accurately by all models. Without image input, late-stage windows were the hardest, and accuracy on them was 12--21 percentage points lower than on middle-stage windows; with image input, this gap narrowed to 5--12 percentage points.

\begin{table}[!htbp]
\centering
\renewcommand{\tablename}{Supplementary Table}%
\setlength{\tabcolsep}{4pt}
\caption{Cell fate accuracy (\%) by developmental stage on one train--test split (seed 42). Test windows were grouped by the time point of their last input observation into three equal intervals of the time range covered by the test windows; numbers of windows are given in parentheses. All models received age, size and gene inputs; image-based embedding models additionally received the 2D slice at the last input time point.}
\label{supp:stage_acc}
\begin{tabular}{llccc}
\toprule
\textbf{Model} & \textbf{Predictor} & \textbf{Early (207)} & \textbf{Middle (2,717)} & \textbf{Late (4,544)} \\
\midrule
Conventional & Linear & 67.6 & 84.0 & 64.7 \\
             & MLP    & 69.6 & 85.6 & 64.3 \\
\midrule
Embedding    & Linear & 71.0 & 76.7 & 62.7 \\
             & MLP    & 70.5 & 80.9 & 68.6 \\
\midrule
Embedding + raw image & Linear & 69.6 & 80.9 & 71.0 \\
                      & MLP    & 71.5 & 81.0 & 76.2 \\
\midrule
Embedding + segmented image & Linear & 71.0 & 80.8 & 68.7 \\
                            & MLP    & 71.5 & 82.8 & 75.7 \\
\bottomrule
\end{tabular}
\end{table}

\end{document}